\documentclass[aps,prd,twocolumn,superscriptaddress,nofootinbib,floatfix,longbibliography]{revtex4-2}

\usepackage{amsmath,amssymb}
\usepackage{graphicx}
\usepackage{bm}
\usepackage[colorlinks=true,linkcolor=blue,citecolor=blue,urlcolor=blue]{hyperref}

\newcommand{\cN}{\mathcal{N}}
\newcommand{\cP}{\mathcal{P}}

\begin{document}

\title{Geometrothermodynamics and thermodynamic topology of the Kerr--Bertotti--Robinson black hole}

\author{Anuar Idrissov}
\email{anuar.idrissov@gmail.com}
\affiliation{Instituto de Ciencias Nucleares, Universidad Nacional Aut\'onoma de M\'exico, AP 70543, Mexico City, Mexico}
\affiliation{Fesenkov Astrophysical Institute, Observatory 23, 050020, Almaty, Kazakhstan}
\affiliation{Al-Farabi Kazakh National University, Al-Farabi av. 71, 050040, Almaty, Kazakhstan}

\author{Hernando Quevedo}
\email{quevedo@nucleares.unam.mx}
\affiliation{Instituto de Ciencias Nucleares, Universidad Nacional Aut\'onoma de M\'exico, AP 70543, Mexico City, Mexico}
\affiliation{Dipartimento di Fisica and ICRA, Universit\`a di Roma ``La Sapienza'', I-00185 Roma, Italy}
\affiliation{Al-Farabi Kazakh National University, Al-Farabi av. 71, 050040, Almaty, Kazakhstan}

\date{\today}

\begin{abstract}
We study the thermodynamics of the Kerr--Bertotti--Robinson (KBR) black hole, which describes a rotating black hole immersed in a uniform magnetic field, by means of geometrothermodynamics (GTD) and thermodynamic topology. The fundamental equation of the KBR black hole has the same form as that of the Kerr--Newman black hole. However, the electric charge is not a free parameter, since it is induced by the rotation of the black hole in the external field, and this restricts the physical domain of the equilibrium space. We show that the curvature singularities obtained in GTD reproduce the physically accessible segment of the Davies curve, in agreement with the thermodynamic properties of the KBR black hole. We then show that the existence of an upper bound on the entropy, which holds for the configurations whose outer horizon lies at a finite positive radius, modifies the thermodynamic topology, leading to a different topological number at low temperatures in the canonical ensemble. We also show how the signature of a GTD metric is related to the winding numbers of black hole states, and how its curvature singularities are related to the generation and annihilation of topological defects. Interestingly, for sufficiently strong external fields the heat capacity at fixed angular momentum and magnetic field exhibits additional zeros, a new region of negative values and, in an intermediate range of field strengths, an additional divergence. Our results show that thermodynamic systems described by identical fundamental equations can exhibit different phase transition structures and topological properties as a consequence of the restrictions on their physical equilibrium spaces.
\end{abstract}

\maketitle

\section{Introduction}
\label{sec:intro}

Black holes in nature are not isolated objects. They are surrounded by matter and electromagnetic fields, and the interaction between the rotation of a black hole and an external magnetic field provides a mechanism for the production of relativistic jets~\cite{Blandford:1977ds}. It is then natural to look for solutions of the Einstein--Maxwell equations that describe black holes immersed in external magnetic fields. A classic example is the solution obtained by Wald in 1974 for a test electromagnetic field on the Kerr background~\cite{Wald:1974np}. Exact solutions that include the backreaction of the electromagnetic field on the geometry were found shortly afterwards by Ernst and by Ernst and Wild~\cite{Ernst:1976mzr,Ernst:1976bsr}, who considered black holes immersed in the Melvin magnetic universe~\cite{Melvin:1963qx}. However, the asymptotic structure of these spacetimes makes the definition of conserved quantities, and in particular of the mass of the black hole, far from trivial~\cite{Gibbons:2013yq,Gibbons:2013dna,Astorino:2016hls}.

Recently, Podolsk\'y and Ovcharenko obtained an exact solution describing a rotating black hole immersed in the Bertotti--Robinson electromagnetic background~\cite{Podolsky:2025tle,Ovcharenko:2025cpm}. The Bertotti--Robinson spacetime~\cite{Bertotti:1959pf,Robinson:1959ev} is a conformally flat solution of the Einstein--Maxwell equations with a uniform electromagnetic field, and the new solution, which we refer to as the original Kerr--Bertotti--Robinson (KBR) solution, depends on three parameters, $m$, $a$ and $B$, related to the mass, rotation and strength of the external field, respectively. It reduces to the Kerr solution for $B=0$, to the Schwarzschild--Bertotti--Robinson solution for $a=0$, and to the Bertotti--Robinson background in the absence of the black hole.

Since the KBR spacetime is not asymptotically flat, the formulation of its thermodynamics is not straightforward. The problem was addressed by Hu, Cai and Wang (HCW)~\cite{Hu:2026ldn}, who calculated the conserved charges by means of the covariant phase space formalism. Besides the angular momentum $J$, the black hole carries an electric charge $Q$, which is induced by its rotation in the external electromagnetic field. HCW showed that the variation of the charge associated with coordinate time translations is not integrable and that integrability alone does not determine the mass uniquely. They then adopted the Christodoulou--Ruffini mass formula~\cite{Christodoulou:1970wf,Christodoulou:1971pcn}, which leads to the first law and the Smarr relation in their standard forms, without an explicit magnetic work term. Shortly afterwards, the original KBR solution was identified as a particular member of the more general Kerr--Newman--Bertotti--Robinson family~\cite{Ovcharenko:2026knbr}, which also contains an uncharged rotating black hole whose thermodynamics was studied in~\cite{Kubiznak:2026kbr}. For the general family, Zhang, Zhang and Chen~\cite{Zhang:2026knbr} obtained the Christodoulou--Ruffini mass by imposing integrability together with the requirement that the Kerr--Newman mass is recovered when the external field vanishes. The same mass was subsequently obtained from an integrability analysis without thermodynamic input~\cite{Hu:2026int} and by the background subtraction method~\cite{Yan:2026bs}. The global structure of the KBR spacetime was investigated in~\cite{Zhou:2026kbr}, see also~\cite{Zhou:2026notes,Zhou:2026knbrext}, and optical and thermodynamic properties in \cite{Hassanabadi:2026fzz}. In the present article we consider the original KBR solution, with its induced electric charge, and adopt the thermodynamic formulation of HCW.

Once the first law is established, one can study the thermodynamic stability of the black hole, its phase transitions and the way in which the external field affects its thermodynamic response. This is the aim of the present work, where we address these questions by means of two geometric approaches, namely geometrothermodynamics (GTD) and thermodynamic topology.

The idea of describing thermodynamics in geometric terms goes back to the works of Weinhold~\cite{Weinhold:1976} and Ruppeiner~\cite{Ruppeiner:1979,Ruppeiner:1995zz}, who introduced Hessian metrics in the space of equilibrium states. In thermodynamic geometry, curvature is used to characterize thermodynamic interactions, and curvature singularities can be associated with phase transitions. GTD~\cite{Quevedo:2006xk,Quevedo:2007mj} incorporates Legendre invariance by introducing metrics in the thermodynamic phase space that are invariant under specified classes of Legendre transformations. The corresponding metrics of the equilibrium space are induced by the conditions of thermodynamic equilibrium. In black hole thermodynamics, the fundamental equations are generally quasi-homogeneous rather than homogeneous of degree one, and this property must be taken into account in the construction of the GTD metrics~\cite{Quevedo:2017tgz,Quevedo:2018ilb,Quevedo:2022gia}. The formalism has been applied to several black hole spacetimes; see, for instance, Refs.~\cite{Quevedo:2008xn,Ladino:2024ned,Ladino:2025kads,Ladino:2026sgra,Ladino:2026qos,Quevedo:2026review} and references therein. In particular, the curvature of the equilibrium space has been used to investigate phase transitions and to characterize effective microscopic interactions in charged, rotating and quantum-corrected black holes~\cite{Ladino:2024ned,Ladino:2025kads,Ladino:2026qos}. The GTD of the Reissner--Nordstr\"om, Kerr and Kerr--Newman black holes in the quasi-homogeneous formulation is reviewed in~\cite{Quevedo:2026ijmpa}; see also~\cite{Alvarez:2008wa,Quevedo:2026npb}.

In thermodynamic topology~\cite{Wei:2021vdx,Wei:2022dzw}, equilibrium black hole states are represented as topological defects of a vector field constructed from a generalized free energy. Each isolated, nondegenerate defect is characterized by a winding number, whose sign distinguishes branches with positive and negative thermal response in the ensemble under consideration. The sum of the winding numbers defines a topological number that can be used to classify black hole systems~\cite{Wu:2022whe,Wei:2024gfz,Wei:2026review}; see also~\cite{Zhu:2024rot,Zhang:2026unify}. Topological numbers that depend on the parameter $\tau$ introduced below have also been reported~\cite{Wu:2024tdep}. The two approaches look at the same system from different angles: the curvature analysis of GTD provides local information about the equilibrium space, while thermodynamic topology characterizes the global distribution of equilibrium states through their topological numbers. One of the aims of the present article is to make the relation between these two descriptions explicit; relations between thermodynamic geometry, including GTD, and thermodynamic topology have also been discussed in~\cite{Hazarika:2025euler,Sekhmani:2025rmbh}.

The KBR black hole offers an interesting opportunity in this respect. Its fundamental equation is the same as that of the Kerr--Newman black hole, but the two equilibrium spaces are different. In the Kerr--Newman solution the electric charge is an independent parameter, while in the original KBR solution it is induced by the rotation in the external electromagnetic field. Then the question is: do two black holes with the same fundamental equation necessarily share the same thermodynamic properties? In the present article we show that the answer is negative. For generic rotating KBR configurations, the entropy $S$, the angular momentum $J$ and the electric charge $Q$ can be used as local coordinates of the equilibrium space, but their physically admissible values are restricted by the spacetime parameters. We determine these restrictions and derive an upper bound on the entropy at fixed $J$ and nonzero $Q$. This bound removes part of the Davies curve, whose physically accessible segment is reproduced by the curvature singularities obtained in GTD, and it modifies the topological number. We also study the thermal response along processes at fixed angular momentum and external magnetic field. The KBR black hole thus provides a clear example of how the physical domain of a fundamental equation affects the thermodynamic properties of a system.

The article is organized as follows: in Sec.~\ref{sec:kbr} we review the KBR spacetime, its thermodynamic quantities and the physical domain of its parameters. In Sec.~\ref{sec:thermo} we analyze the fundamental equation and the response functions, and in Sec.~\ref{sec:gtd} we apply GTD. Section~\ref{sec:field} is devoted to the influence of the external field on the thermodynamic properties of the black hole, while in Sec.~\ref{sec:topo} we study its thermodynamic topology and establish the correspondence with GTD. Finally, in Sec.~\ref{sec:con} we summarize and discuss our results. Throughout the article we make use of units such that $G=c=\hbar=k_B=1$.

\section{The Kerr--Bertotti--Robinson black hole}
\label{sec:kbr}
In this section we briefly review the KBR spacetime and its thermodynamic quantities, and we determine the domain of the parameters for which the solution describes a black hole with two horizons.

\subsection{Spacetime and horizons}

In the conventions of HCW~\cite{Hu:2026ldn}, the line element of the KBR spacetime reads
\begin{eqnarray}
ds^2 &=& \frac{1}{\Sigma^2}\bigg[ -\frac{F}{\rho^2}\left(dt-\frac{a\sin^2\theta}{P_0}\,d\varphi\right)^2 + \frac{\rho^2}{F}\,dr^2 + \frac{\rho^2}{P}\,d\theta^2 \nonumber\\
&& + \frac{P}{\rho^2}\sin^2\theta\left(a\,dt-\frac{r^2+a^2}{P_0}\,d\varphi\right)^2\bigg]\,,
\label{metric}
\end{eqnarray}
where
\begin{eqnarray}
\rho^2 &=& r^2+a^2\cos^2\theta\,, \qquad F=(1+B^2r^2)\,\Delta\,, \\
P &=& 1+B^2\left(m^2\frac{I_2}{I_1^2}-a^2\right)\cos^2\theta\,,\\
\Sigma^2 &=& 1+B^2r^2-B^2\Delta\cos^2\theta\,,\\
\Delta &=& \left(1-B^2m^2\frac{I_2}{I_1^2}\right)r^2-2m\frac{I_2}{I_1}\,r+a^2\,,
\label{Delta}
\end{eqnarray}
and
\begin{equation}
I_1=1-\frac{1}{2}B^2a^2\,,\qquad I_2=1-B^2a^2\,.
\end{equation}
The constant $P_0=P(\theta=0)$ ensures the absence of conical singularities on the axis when $\varphi$ has period $2\pi$. It reads
\begin{equation}
P_0=1+B^2\left(m^2\frac{I_2}{I_1^2}-a^2\right)=\frac{I_2\left(I_1^2+B^2m^2\right)}{I_1^2}\,.
\end{equation}
The explicit form of the electromagnetic potential, which is not needed for the present analysis, can be found in Refs.~\cite{Podolsky:2025tle,Hu:2026ldn}.

The horizons are determined by the equation $\Delta=0$. We denote the coefficient of $r^2$ in Eq.~(\ref{Delta}) by
\begin{equation}
A_2=1-B^2m^2\frac{I_2}{I_1^2}\,.
\end{equation}
For $m>0$, $a\ne0$, $A_2>0$ and $m^2I_2>a^2I_1^2$, the equation $\Delta=0$ has two distinct positive roots,
\begin{equation}
r_\pm=\frac{I_1\left(mI_2\pm\sqrt{m^2I_2-a^2I_1^2}\right)}{I_1^2-B^2m^2I_2}\,,
\label{rpm}
\end{equation}
which determine the outer and inner horizons, respectively. They coincide in the extremal limit,
\begin{equation}
m^2I_2=a^2I_1^2\,.
\label{ext}
\end{equation}
As $A_2\to0^+$ with $m^2I_2>a^2I_1^2$, the outer horizon moves to infinity. For $A_2<0$, the positive root has the character of a cosmological horizon~\cite{Zhou:2026kbr}, while the negative root, which is the continuation of $r_+$ through $r=\infty$, more closely resembles a black hole horizon~\cite{Zhou:2026kbr}. In fact, $r=\infty$ is not a boundary of the KBR spacetime, which can be extended beyond it~\cite{Zhou:2026notes,Zhou:2026knbrext}. The configurations with $A_2<0$ therefore have two horizons of a different nature, which in general have different temperatures, and the single-horizon thermodynamic description of HCW does not apply to them directly. We stress that the thermodynamic quantities introduced below remain analytic across $A_2=0$ when $r_+$ is continued through $r=\infty$; the boundary of the domain obtained below reflects the restriction to $A_2>0$, i.e., a condition on the causal structure, rather than a thermodynamic singularity. In the following we restrict the analysis of rotating black holes to the configurations with two distinct horizons, for which the parameters must satisfy the conditions
\begin{equation}
A_2>0\,,\qquad m^2I_2>a^2I_1^2\,,
\label{domain}
\end{equation}
where the second condition implies $B^2a^2<1$. We consider the static limit separately, since $r_-=0$ does not represent an inner horizon in this case.

\begin{figure*}[t]
\centering
\includegraphics[width=1\textwidth]{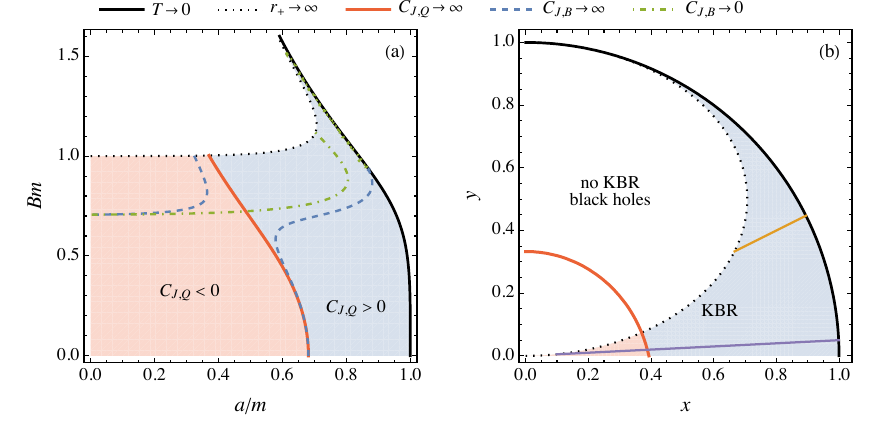}
\caption{(a) Domain of KBR black holes in the plane of the parameters of the metric. Black holes with two horizons exist in the shaded region, which is bounded by the extremal curve (solid black line), where $T\to0$, and by the curve $A_2=0$ (dotted line), on which the outer horizon reaches $r_+\to\infty$. The red line is the Davies curve, on which the heat capacity $C_{J,Q}$ diverges; $C_{J,Q}$ is negative to the left of this curve and positive to the right. The dashed blue and dot-dashed green lines are the curves on which the heat capacity at fixed external field, $C_{J,B}$, diverges and vanishes, respectively (see Sec.~\ref{sec:field}). (b) The same domain in the equilibrium space, in terms of the variables $x$ and $y$ of Eq.~(\ref{xy}). Kerr--Newman black holes fill the whole quarter of the disk $x^2+y^2<1$. KBR black holes exist only in the shaded region outside the ellipse $x^2=2y(1-y)$ (dotted line), which is the image of the curve $A_2=0$. The red line is the Davies curve $\cN=0$. The lower (purple) and upper (orange) straight lines are processes at constant $J$ and $Q$ with $Q^2/J=0.1$ and $Q^2/J=1$, respectively, which are used in Sec.~\ref{sec:topo}. The legend applies to both panels; the curves of $C_{J,B}$ are shown only in panel (a).}
\label{fig:domain}
\end{figure*}

The conditions (\ref{domain}) are invariant under the rescaling $m\to\lambda m$, $a\to\lambda a$, $B\to B/\lambda$. We can therefore represent the domain in the plane of the dimensionless quantities $a/m$ and $Bm$, as shown in Fig.~\ref{fig:domain}(a). For this purpose, we take $a\geq0$ and $B\geq0$. In the absence of the external field, we recover the Kerr condition $a<m$. In the static limit, the condition $A_2>0$ reduces to $Bm<1$. Arbitrarily large values of $Bm$ are possible only in a narrow region close to extremality.

\subsection{Thermodynamic quantities}

The entropy is one quarter of the area of the outer horizon~\cite{Bekenstein:1973ur}. From the metric (\ref{metric}), we obtain
\begin{equation}
S=\frac{\pi}{P_0}\,\frac{r_+^2+a^2}{1+B^2r_+^2}\,.
\label{S}
\end{equation}
The angular momentum and the electric charge were calculated in Ref.~\cite{Hu:2026ldn}. Using the identity $4+B^4a^4+4B^2(m^2-a^2)=4(I_1^2+B^2m^2)$, we can express them as
\begin{eqnarray}
J&=&\frac{m\,a\,I_1^3}{I_2\left(I_1^2+B^2m^2\right)^2}\,, \label{J}\\
Q&=&-\frac{B\,m\,a\,I_1}{\sqrt{I_2}\left(I_1^2+B^2m^2\right)}\,. \label{Q}
\end{eqnarray}
The charge vanishes if either $B=0$ or $a=0$, which shows that it is induced by the rotation of the black hole in the external field. From Eqs.~(\ref{J}) and (\ref{Q}) it is easy to see that the charge and the angular momentum are related by
\begin{equation}
Q=-\frac{B\,P_0}{\sqrt{I_2}}\,J\,.
\label{QJ}
\end{equation}
The sign of the charge depends on the orientation of the field with respect to the axis of rotation and on the conventions used for the electromagnetic potential~\cite{Zhang:2026knbr}. The results below are independent of this sign.

The fundamental equation of the KBR black hole in the mass representation is given by the Christodoulou--Ruffini formula~\cite{Christodoulou:1970wf,Christodoulou:1971pcn},
\begin{equation}
M^2=\frac{S}{4\pi}+\frac{Q^2}{2}+\frac{\pi\left(Q^4+4J^2\right)}{4S}\,.
\label{CR}
\end{equation}
As mentioned in the Introduction, this relation was assumed in Ref.~\cite{Hu:2026ldn}. It was later shown to follow from integrability and the Kerr--Newman limit~\cite{Zhang:2026knbr}, and it was confirmed independently in Refs.~\cite{Hu:2026int,Yan:2026bs}. In terms of the parameters of the metric, Eq.~(\ref{CR}) yields
\begin{equation}
M=\frac{m\,I_1\sqrt{(1+B^2a^2)I_1^2+B^4m^2a^2}}{\sqrt{I_2}\left(I_1^2+B^2m^2\right)^{3/2}}\,.
\label{Mm}
\end{equation}
It is important to keep in mind that, in general, the parameter $m$ does not coincide with mass $M$ of the black hole. For $B=0$, we recover $M=m$ and in the static case ($a=0$), we obtain
\begin{equation}
M=\frac{m}{(1+B^2m^2)^{3/2}}\,,\qquad S=4\pi M^2\,.
\label{static}
\end{equation}
Interestingly, for a fixed value of $B>0$, the mass is not a monotonic function of $m$, and it reaches the maximum value $M_{\rm max}=2/(3\sqrt3\,B)$ at $Bm=1/\sqrt2$. As we shall see in Sec.~\ref{sec:field}, this value plays a role in the thermodynamics at fixed external field.

The temperature entering the first law is the Hawking temperature associated with the appropriately normalized horizon generator. It is related to the temperature $T_H$ associated with the original normalization of the time coordinate by
\begin{equation}
T=\alpha\,T_H\,,\qquad T_H=\frac{\left(1+B^2r_+^2\right)\Delta'(r_+)}{4\pi\left(r_+^2+a^2\right)}\,,
\label{TH}
\end{equation}
where a prime denotes the derivative with respect to $r$ and
\begin{equation}
\alpha=\frac{I_1^2\sqrt{I_2}}{\sqrt{I_1^2+B^2m^2}\,\sqrt{(1+B^2a^2)I_1^2+B^4m^2a^2}}
\end{equation}
is the normalization factor associated with the mass (\ref{CR})~\cite{Hu:2026ldn,Zhang:2026knbr}. The angular velocity $\Omega$ and the electric potential $\Psi$ are also redefined as described in these references, namely $\Omega=\alpha(\Omega_H-\Omega_{\rm int})$ and $\Psi=\alpha(\Psi_H-\Psi_{\rm int})$, where $\Omega_H$ and $\Psi_H$ are the values on the horizon and $\Omega_{\rm int}$, $\Psi_{\rm int}$ are the subtraction terms given in~\cite{Hu:2026ldn}. With these definitions, the first law and the Smarr relation read
\begin{eqnarray}
dM&=&T\,dS+\Omega\,dJ+\Psi\,dQ\,,\label{firstlaw}\\
M&=&2TS+2\Omega J+\Psi Q\,,\label{smarr}
\end{eqnarray}
respectively. The first law contains no independent work term associated with the external field, since the variations of $B$ are implicitly contained in the variations of $S$, $J$ and $Q$. Since $B$ is locally a function of $(S,J,Q)$ (see Sec.~\ref{sec:domain}), a process at fixed $J$ and $Q$ in general changes the external field and, therefore, the Bertotti--Robinson background itself. We have verified that the temperature obtained from $T=(\partial M/\partial S)_{J,Q}$ coincides with the normalized temperature in Eq.~(\ref{TH}).

\section{Fundamental equation and response functions}
\label{sec:thermo}

In this section we study the thermodynamic properties that follow from the fundamental equation. According to Eq.~(\ref{CR}), in the mass representation it reads 
\begin{equation}
M(S,J,Q)=\left[\frac{S}{4\pi}+\frac{Q^2}{2}+\frac{\pi\left(Q^4+4J^2\right)}{4S}\right]^{1/2}\,.
\label{fund}
\end{equation}
This is a quasi-homogeneous function of degree $\beta_M$. Under the rescaling $S\to\lambda^{\beta_S}S$, $J\to\lambda^{\beta_J}J$ and $Q\to\lambda^{\beta_Q}Q$, it transforms as $M\to\lambda^{\beta_M}M$, provided that
\begin{equation}
\beta_J=\beta_S\,,\qquad \beta_Q=\frac{\beta_S}{2}\,,\qquad \beta_M=\frac{\beta_S}{2}\,.
\label{betas}
\end{equation}
The Euler identity for quasi-homogeneous functions, $\beta_SST+\beta_JJ\Omega+\beta_QQ\Psi=\beta_MM$, reduces to the Smarr relation (\ref{smarr}). In the following, we set $\beta_S=2$, so that $\beta_M=1$.

It is convenient to introduce the dimensionless variables
\begin{equation}
x=\frac{2\pi J}{S}\,,\qquad y=\frac{\pi Q^2}{S}\,,
\label{xy}
\end{equation}
and define
\begin{equation}
\Xi=(1+y)^2+x^2\,.
\end{equation}
In the Kerr limit we have $x=a/r_+$ and in terms of these variables the fundamental equation takes the simple form $M=\sqrt{S\,\Xi/4\pi}$. Then the intensive variables $T=M_{,S}$, $\Omega=M_{,J}$ and $\Psi=M_{,Q}$ read
\begin{eqnarray}
T&=&\frac{1-x^2-y^2}{4\sqrt{\pi S\,\Xi}}\,,\label{T}\\
\Omega&=&\sqrt{\frac{\pi}{S}}\;\frac{x}{\sqrt{\Xi}}\,,\qquad
\Psi=\sqrt{\frac{\pi}{S}}\;\frac{Q\,(1+y)}{\sqrt{\Xi}}\,.
\end{eqnarray}
As we can see, the temperature vanishes on the circle $x^2+y^2=1$, which corresponds to the extremal limit, and is positive for  $x^2+y^2<1$.

The response functions are determined by the second derivatives of $M$, whose explicit expressions are given in Appendix~\ref{app:der}. The heat capacity at constant angular momentum and charge is
\begin{equation}
C_{J,Q}=T\left(\frac{\partial S}{\partial T}\right)_{J,Q}=\frac{M_{,S}}{M_{,SS}}=\frac{2S\,\Xi\left(1-x^2-y^2\right)}{\cN}\,,
\label{CJQ}
\end{equation}
where
\begin{equation}
\cN=3\left(x^2+y^2\right)^2+(8y+6)\left(x^2+y^2\right)-1\,.
\label{N}
\end{equation}
The heat capacity is negative for $\cN<0$, a  region that contains the Schwarzschild limit $x=y=0$, where $C=-8\pi M^2$, and it is positive for $\cN>0$, in particular, close to extremality. The two regions are separated by the curve
\begin{equation}
\cN(x,y)=0\,,
\label{davies}
\end{equation}
on which $C_{J,Q}$ diverges and changes sign. This is the well known second-order phase transition found by Davies~\cite{Davies:1977bgr,Davies:1978zz}. For the Kerr black hole ($y=0$), Eq.~(\ref{davies}) gives $x^2=(2\sqrt3-3)/3$, which corresponds to $J^2/M^4=2\sqrt3-3$, i.e., $|a|/M\simeq0.681$. Similarly, for the Reissner--Nordstr\"om black hole ($x=0$) we have $\cN=(1+y)^3(3y-1)$, so that the transition occurs at $y=1/3$, i.e., $Q^2/M^2=3/4$.

Consider now the ensemble in which the angular velocity and the electric potential are kept fixed. The corresponding heat capacity is
\begin{equation}
C_{\Omega,\Psi}=-\frac{2S\left(1-x^2-y^2\right)(1+y)^3}{\Xi\,\cP_I}\,,
\label{COP}
\end{equation}
where
\begin{equation}
\cP_I=(1+y)^2(1-y)+x^2(1+3y)\,.
\label{PI}
\end{equation}
In deriving Eq.~(\ref{COP}), we used the response in the $(J,Q)$ sector,
\begin{equation}
M_{,JJ}M_{,QQ}-M_{,JQ}^2=\frac{2\pi^2(1+y)^3}{S^2\,\Xi^2}\,.\label{minor}
\end{equation}
Since $0\leq y<1$ for nonextremal black holes, $\cP_I$ is positive, and $C_{\Omega,\Psi}$ is therefore negative and finite. In other words, the black hole is always locally thermally unstable at fixed angular velocity and electric potential, and the Davies transition is a feature of the ensemble with fixed $J$ and $Q$.

It is important to stress that all the results obtained so far follow from the fundamental equation (\ref{fund}) alone, and therefore they hold for the Kerr--Newman black hole as well. As we show next, the difference between the two black holes arises from the physical domain of the equilibrium space.

\subsection{The domain of KBR black holes in the equilibrium space}
\label{sec:domain}

Equations (\ref{S})--(\ref{Q}) define a map from the parameters $(m,a,B)$ to the thermodynamic variables $(S,J,Q)$. In the static case we have $J=Q=0$ for any value of $B$, so that the Jacobian of the map vanishes and the entire family of static KBR black holes is mapped onto the Schwarzschild line $S=4\pi M^2$. For rotating black holes, on the other hand, the map is locally invertible, as we now show.

Let us first consider the boundary $A_2=0$ of the domain (\ref{domain}), where the outer horizon moves to infinity. In this limit Eqs.~(\ref{S})--(\ref{Q}) yield
\begin{equation}
S\to\frac{\pi}{P_0B^2}\,,\qquad x\to\frac{a}{m}\,,\qquad y\to\frac{B^2a^2}{2-B^2a^2}\,.
\end{equation}
The condition $A_2=0$ implies $a^2/m^2=B^2a^2I_2/I_1^2$. Eliminating $B^2a^2$, we obtain
\begin{equation}
x^2=2y(1-y)\,.
\label{ellipse}
\end{equation}
This is an ellipse that passes through the origin and touches the extremal circle at $(x,y)=(0,1)$.

In order to determine the image of the entire domain, we consider $aB\ne0$ and $m>0$, and introduce the auxiliary variables
\begin{equation}
u=B^2a^2\,,\quad v=\frac{B^2m^2I_2}{I_1^2}\,,\quad z=\sqrt{\frac{1-u}{1+B^2r_+^2}}\,.
\end{equation}
The conditions (\ref{domain}) reduce to $0<u<v<1$. Solving the horizon equation for $v$ gives
\begin{equation}
v=\frac{(1-u)(1-z)^2}{1-u-z^2}\,,\qquad 0<z<1-u\,,
\end{equation}
where the range of $z$ corresponds to the outer horizon. Substituting into Eqs.~(\ref{S})--(\ref{Q}), we obtain
\begin{eqnarray}
x^2&=&\frac{4u(1-u-z^2)}{(1+z)^2(2-u-2z)^2}\,,\\
y&=&\frac{u(1-z)}{(1+z)(2-u-2z)}\,.
\end{eqnarray}
From these expressions it is easy to see that $x^2-2y(1-y)=zx^2>0$, which, together with the condition of positive temperature, gives
\begin{equation}
2y(1-y)<x^2<1-y^2\,.
\label{region}
\end{equation}

Conversely, for $S>0$ and $y>0$, the inequalities (\ref{region}) imply $0<y<1$. The inverse transformation reads
\begin{eqnarray}
z&=&1-\frac{2y(1-y)}{x^2}\,,\\
u&=&\frac{2y(1-z)(1+z)}{1-z+y(1+z)}\,.
\end{eqnarray}
Equation (\ref{region}) implies $0<z<(1-y)/(1+y)$, or equivalently $0<z<1-u$. The expression for $v$ then gives $u<v<1$. Indeed, the differences $v-u$ and $1-v$ have positive numerators $(1-u-z)^2$ and $z[2(1-u)-(2-u)z]$, respectively, and the common denominator $1-u-z^2$ is positive. The parameters of the spacetime are recovered from
\begin{equation}
B^2=\frac{\pi(1-z^2)}{SP_0}\,,\quad a^2=\frac{u}{B^2}\,,\quad m^2=\frac{I_1^2v}{B^2(1-u)}\,,
\end{equation}
where $P_0=1-u+v$ and $I_1=1-u/2$. The signs of $a$ and $B$ follow from Eqs.~(\ref{J}) and (\ref{Q}). The reconstructed radius satisfies the horizon equation and corresponds to the outer horizon. Thus, Eq.~(\ref{region}) gives necessary and sufficient conditions for charged rotating nonextremal KBR black holes. The inverse is smooth, so that $S$, $J$ and $Q$ are independent local coordinates in this domain. The external field is locally determined by these variables, in agreement with the first law (\ref{firstlaw}).

For $B=0$ and $a\ne0$, Eq.~(\ref{region}) reduces to the Kerr condition $0<x^2<1$. The map is also locally invertible there: at $B=0$, $Q_{,B}=-ma\ne0$, $Q_{,m}=Q_{,a}=0$, and $\partial(S,J)/\partial(m,a)=4\pi m^2 r_+/(r_+-m)>0$. The static configurations correspond to the origin and must be considered separately.

While the upper inequality in Eq.~(\ref{region}) is the usual condition for nonextremal black holes, $S^2>\pi^2(4J^2+Q^4)$, the lower inequality is specific to the KBR black hole. For $Q\ne0$ it implies
\begin{equation}
S<S_{\rm max}=\frac{\pi\left(Q^4+2J^2\right)}{Q^2}\,.
\label{Smax}
\end{equation}
Thus, for fixed nonzero angular momentum and charge, the entropy is restricted to the interval
\begin{equation}
\pi\sqrt{4J^2+Q^4}<S<S_{\rm max}\,.
\end{equation}
The upper bound disappears as $Q\to0$ at fixed nonzero $J$, which corresponds to the Kerr limit. We recall that this bound refers to the configurations with $A_2>0$. If the continuation of the family to $A_2<0$ discussed in Sec.~\ref{sec:kbr} were admitted, it would cover the band $y(1-y)<x^2<2y(1-y)$ inside the ellipse (\ref{ellipse}), with positive temperature.

The region (\ref{region}) is shown in Fig.~\ref{fig:domain}(b). For $J\geq0$, the Kerr--Newman black holes fill the whole quarter of the disk, whereas the interior of the ellipse (\ref{ellipse}) is not accessible to KBR black holes. The excluded region contains the Reissner--Nordstr\"om limit and, more generally, configurations with small angular momentum and large charge. Close to the origin, the boundary is $y\simeq x^2/2$, which corresponds to $|Q|/M\simeq |J|/(\sqrt2M^2)$. Physically, this means that the external field can induce only a limited charge for a given mass and angular momentum. The narrow region between the upper part of the ellipse and the extremal circle corresponds to the configurations with strong fields in Fig.~\ref{fig:domain}(a). As we shall see, the upper bound on the entropy has important consequences for the phase transitions and the thermodynamic topology of the black hole.

\section{Geometrothermodynamics}
\label{sec:gtd}

\subsection{GTD metrics}

We briefly recall the elements of GTD that are needed here; details can be found in~\cite{Quevedo:2006xk,Quevedo:2017tgz,Quevedo:2018ilb,Quevedo:2022gia} and~\cite{Quevedo:2026ijmpa,Quevedo:2026npb,Quevedo:2026review}. The GTD of the Kerr--Newman fundamental equation, which coincides with Eq.~(\ref{fund}), was analyzed in~\cite{Alvarez:2008wa,Quevedo:2026ijmpa}; here we use the same formalism and focus on the consequences of the restricted physical domain of the KBR black hole. Consider a system with $n$ thermodynamic degrees of freedom described by a fundamental equation $\Phi=\Phi(E^a)$, $a=1,\dots,n$, where $\Phi$ is the thermodynamic potential and $E^a$ are the extensive variables. The equilibrium states form an $n$-dimensional space $\mathcal{E}$ with coordinates $E^a$. GTD equips $\mathcal{E}$ with a metric that is obtained from a Legendre-invariant metric defined on the $(2n+1)$-dimensional phase space with coordinates $(\Phi,E^a,I_a)$, where $I_a$ are the intensive variables. On $\mathcal{E}$, they satisfy $I_a=\partial\Phi/\partial E^a$. The metrics that induce $g^I$ and $g^{II}$ are invariant under total Legendre transformations, whereas the metric that induces $g^{III}$ is also invariant under partial Legendre transformations. If the fundamental equation is quasi-homogeneous, $\Phi(\lambda^{\beta_a}E^a)=\lambda^{\beta_\Phi}\Phi(E^a)$, they induce on $\mathcal{E}$ the line elements
\begin{eqnarray}
g^{I}&=&\beta_\Phi\Phi\,\delta_a^{\ b}\,\frac{\partial^2\Phi}{\partial E^b\partial E^c}\,dE^a dE^c\,,\label{gI}\\
g^{II}&=&\beta_\Phi\Phi\,\eta_a^{\ b}\,\frac{\partial^2\Phi}{\partial E^b\partial E^c}\,dE^a dE^c\,,\label{gII}\\
g^{III}&=&\sum_{a=1}^{n}\beta_aE^a\frac{\partial\Phi}{\partial E^a}\,\frac{\partial^2\Phi}{\partial E^a\partial E^c}\,dE^a dE^c\,,\label{gIII}
\end{eqnarray}
where $\delta_a^{\ b}={\rm diag}(1,1,\dots,1)$, $\eta_a^{\ b}={\rm diag}(-1,1,\dots,1)$, and we used the Euler identity $\beta_aE^aI_a=\beta_\Phi\Phi$ to write the conformal factors. In GTD, the curvature of these metrics contains information about the thermodynamic interaction, and curvature singularities correspond to phase transitions of the system. The singularity conditions relate the curvature singularities to the response functions.

For the KBR black hole in the mass representation we have $\Phi=M$ and $E^a=(S,J,Q)$. With the coefficients (\ref{betas}), Eqs.~(\ref{gI})--(\ref{gIII}) become
\begin{eqnarray}
g^{I}&=&M\big(M_{,SS}\,dS^2+M_{,JJ}\,dJ^2+M_{,QQ}\,dQ^2\nonumber\\
&&+2M_{,SJ}\,dS\,dJ+2M_{,SQ}\,dS\,dQ\nonumber\\
&&+2M_{,JQ}\,dJ\,dQ\big)\,,\label{gIkbr}\\[4pt]
g^{II}&=&M\big(-M_{,SS}\,dS^2+M_{,JJ}\,dJ^2+M_{,QQ}\,dQ^2\nonumber\\
&&+2M_{,JQ}\,dJ\,dQ\big)\,,\label{gIIkbr}\\[4pt]
g^{III}&=&2ST M_{,SS}\,dS^2+2J\Omega M_{,JJ}\,dJ^2\nonumber\\
&&+Q\Psi M_{,QQ}\,dQ^2\nonumber\\
&&+2(ST+J\Omega)M_{,SJ}\,dS\,dJ\nonumber\\
&&+(2ST+Q\Psi)M_{,SQ}\,dS\,dQ\nonumber\\
&&+(2J\Omega+Q\Psi)M_{,JQ}\,dJ\,dQ\,.\label{gIIIkbr}
\end{eqnarray}

\subsection{Singularity conditions}

For the fundamental equation (\ref{fund}), the GTD singularity conditions I and II and the reduced condition III take the form, where by the reduced condition III we mean the vanishing of the product $M_{,SJ}M_{,SQ}M_{,JQ}$ of the mixed second derivatives, which multiply the off-diagonal components of $g^{III}$,
\begin{eqnarray}
{\rm I}:&&\cP_I=0\,,\label{condI}\\
{\rm II}:&&\cN=0\,,\label{condII}\\
{\rm III}:&&JQ=0\,.\label{condIII}
\end{eqnarray}
The functions $\cP_I$ and $\cN$ are given in Eqs.~(\ref{PI}) and (\ref{N}), respectively. Since $\cP_I>0$ in the physical domain, singularity condition I has no solutions. This agrees with the regular behavior of $C_{\Omega,\Psi}$. Singularity condition II determines the Davies curve, on which $C_{J,Q}$ diverges.

For the reduced singularity condition III, the mixed derivatives are
\begin{eqnarray}
M_{,SJ}&=&-\frac{\Omega}{S}-\frac{\Omega T}{M}\,,\\
M_{,SQ}&=&-\frac{\pi Q^3}{2MS^2}-\frac{\Psi T}{M}\,,\\
M_{,JQ}&=&-\frac{\Omega\Psi}{M}\,.
\end{eqnarray}
Their product vanishes only for $JQ=0$ in the non-extremal physical domain. These configurations correspond to the static and Kerr limits. For rotating KBR black holes in a nonvanishing external magnetic field, singularity condition III has no solutions. We compare this reduced condition with the explicit curvature results below.

\subsection{Curvature scalars}

We write the curvature scalars of the three metrics as
\begin{equation}
R^I=\frac{N^I}{D^I}\,,\qquad
R^{II}=\frac{N^{II}}{D^{II}}\,,\qquad
R^{III}=\frac{N^{III}}{D^{III}}\,.
\end{equation}
Quasi-homogeneity implies that the dimensionless combinations $SR^I$, $SR^{II}$ and $SR^{III}$ depend only on $x$ and $y$.

For the metric $g^I$ we obtain
\begin{equation}
D^I=S\,\Xi\,\cP_I^{\,2}\,,
\label{RI}
\end{equation}
with
\begin{eqnarray}
N^I&=&8\pi\big[\left(1+x^2\right)^2+\left(10+13x^2+3x^4\right)y\nonumber\\
&&+\left(22+30x^2+6x^4\right)y^2+\left(12+25x^2\right)y^3\nonumber\\
&&+\left(6x^2-11\right)y^4-14y^5-4y^6\big] \,.
\end{eqnarray}
In agreement with singularity condition I, $R^I$ is finite for all KBR black holes. In the closed disk $x^2+y^2\leq1$, the polynomial $\cP_I$ vanishes only at the point $(x,y)=(0,1)$, where the ellipse (\ref{ellipse}) touches the extremal circle. This point is a limit of KBR configurations that is approached only for $Bm\to\infty$, and $SR^I$ grows without bound in this limit; for instance, $SR^I\simeq1.3\times10^2$ for near-extremal black holes with $Bm=2$. In the static limit $x=y=0$, we obtain $SR^I=8\pi$, and for the extremal Kerr black hole $SR^I=4\pi$. This is the geometric counterpart of the result obtained in Sec.~\ref{sec:thermo}: the heat capacity $C_{\Omega,\Psi}$ has no divergences.

The expression of $R^{II}$ is more involved and we do not write it here. The denominator $D^{II}$ contains the factor $\cN^2$. Its only zeros in the physical domain are given by singularity condition II. The numerical evaluation of the curvature confirms that $N^{II}$ does not cancel the zeros of $D^{II}$ on the Davies curve. Therefore
\begin{equation}
R^{II}\to\infty\quad\Longleftrightarrow\quad\cN=0\quad\Longleftrightarrow\quad C_{J,Q}\to\infty\,,
\end{equation}
i.e., the curvature singularities of $g^{II}$ coincide with the Davies phase transition. The numerical results show that $R^{II}$ diverges to $+\infty$ on both sides of the transition. Away from the transition $R^{II}$ is finite. It takes the value $SR^{II}=40\pi$ in the static limit and it decreases to negative values when extremality is approached; for the extremal Kerr black hole $SR^{II}=-20\pi$.

For $R^{III}$, the possible zeros of the denominator are associated with the factors $x^2y$ and $\cP_{III}$, where the latter polynomial is given in Appendix~\ref{app:der}. The factors $x^2y$ vanish in the Kerr and static limits. However, these zeros are canceled by the numerator: at fixed $x$, $SR^{III}$ has a finite limit as $y\to0$, although the metric $g^{III}$ itself is degenerate at $Q=0$. The polynomial must also be considered when comparing the reduced singularity condition III with the curvature results. A numerical evaluation shows that $\cP_{III}<0$ in the whole closed quarter disk $x^2+y^2\leq1$, $x,y\geq0$, so that it does not vanish in the physical domain. The numerical results for $R^{III}=N^{III}/D^{III}$ show that it is finite and negative throughout the investigated domain of rotating KBR black holes in a nonvanishing external magnetic field, in agreement with singularity condition III.

\begin{figure*}[t]
\centering
\includegraphics[width=1\textwidth]{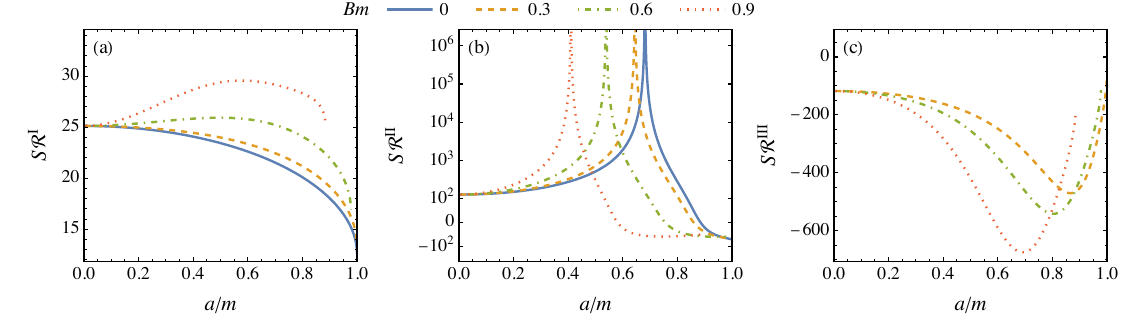}
\caption{Curvature scalars of the three GTD metrics, multiplied by the entropy, as functions of $a/m$ for $Bm=0$, $0.3$, $0.6$ and $0.9$. Each curve ends at the extremal configuration. (a) $R^I$ is positive and regular. (b) $R^{II}$ diverges at the Davies point, where $C_{J,Q}\to\infty$, and changes sign close to extremality; the vertical scale is linear around zero and logarithmic for large values. (c) $R^{III}$ is negative and regular. The case $Bm=0$ is not shown in panel (c) because $g^{III}$ is degenerate for $Q=0$, although the limit $Bm\to0$ of $SR^{III}$ is finite.}
\label{fig:curv}
\end{figure*}

The behavior of the three curvature scalars is illustrated in Fig.~\ref{fig:curv}. The regular behavior of $R^I$ agrees with the absence of divergences of $C_{\Omega,\Psi}$, whereas the singularities of $R^{II}$ reproduce the Davies phase transition. The regular behavior of $R^{III}$ confirms the absence of additional curvature singularities in the investigated physical domain. Thus, the three GTD metrics provide a consistent geometric description of the phase transition structure of the KBR black hole. Similar results have been obtained for other black holes in~\cite{Ladino:2026sgra,Ladino:2026qos}.

\subsection{The enthalpy representation}
\label{sec:enthalpy}

The Davies transition can also be studied with the metric $g^I$ by choosing a thermodynamic potential appropriate to the response function under consideration~\cite{Ladino:2026sgra,Ladino:2026qos}. Let us consider the potential
\begin{equation}
H(S,\Omega,\Psi)=M-\Omega J-\Psi Q=2TS+\Omega J\,,
\end{equation}
which is obtained from $M$ by a partial Legendre transformation and is referred to here as the enthalpy. Its differential is $dH=T\,dS-J\,d\Omega-Q\,d\Psi$. The potential is quasi-homogeneous with weights $\beta_S=2$, $\beta_\Omega=-1$, $\beta_\Psi=0$ and $\beta_H=1$. The Euler identity $2SH_{,S}-\Omega H_{,\Omega}=H$ reproduces the expression above. The partial Legendre transformation is locally well defined because the response matrix in the $(J,Q)$ sector is nonsingular, as follows from Eq.~(\ref{minor}). Applying singularity condition I to $H$ and using the relations between the second derivatives of $H$ and $M$, we obtain
\begin{equation}
M_{,SS}=0\quad\Longleftrightarrow\quad\cN=0\,.
\end{equation}
Since $H=2TS+\Omega J>0$ in the non-extremal physical domain, the conformal factor introduces no additional zeros. Thus, singularity condition I in the enthalpy representation reproduces singularity condition II in the mass representation. This agrees with the criterion proposed in~\cite{Ladino:2026sgra}. An explicit evaluation of the curvature scalar of $g^I$ in the enthalpy representation confirms that it diverges on the Davies curve. In contrast to $R^{II}$, however, it is negative on both sides of the transition; for instance, $SR^I_H=-72\pi$ in the static limit and $SR^I_H=-28\pi$ for the extremal Kerr black hole.

\subsection{Microstructure}

In thermodynamic geometry the sign of the scalar curvature is usually interpreted as an indication of the character of the effective interaction among the microscopic constituents of the system: repulsive for positive curvature, attractive for negative curvature, and absent for vanishing curvature~\cite{Ruppeiner:2010,Wei:2019uqg}. The same convention has been adopted in GTD for the scalar $R^{II}$~\cite{Ladino:2024ned,Ladino:2025kads}. This is an effective interpretation, since the microscopic degrees of freedom of black holes are not known. Moreover, the sign of the curvature depends on the representation. In the stable region $g^{II}$ has Lorentzian signature, so that the fluctuation-theory argument behind this interpretation does not apply directly, and the metric $g^I$ in the enthalpy representation, which also reproduces the Davies transition, has negative curvature on both sides of it (Sec.~\ref{sec:enthalpy}). The conclusions below should therefore be regarded as qualitative.

In the canonical ensemble, the configurations with $C_{J,Q}<0$ are locally unstable and the curvature $R^{II}$ is positive, which indicates an effective repulsive interaction that becomes stronger as the transition approaches. After the transition, the black hole is locally stable, $C_{J,Q}>0$, and $R^{II}$ is still positive, but it decreases rapidly and vanishes on a curve that lies inside the stable region. For the Kerr black hole this happens at $a/M\simeq0.884$. Beyond this curve and up to the extremal limit, $R^{II}$ is negative and the effective interaction is attractive. Thus, the stable phase contains both repulsive and attractive configurations, whereas the locally unstable configurations investigated exhibit effective repulsive interactions. As shown in Fig.~\ref{fig:curv}(b), the external field does not change this picture qualitatively, but it shifts both the transition and the change of sign of the curvature to smaller values of $a/m$. For example, the zero of $R^{II}$ is located at $a/m\simeq0.858$, $0.754$ and $0.580$ for $Bm=0.3$, $0.6$ and $0.9$, respectively.

\section{The role of the external field}
\label{sec:field}

\subsection{The phase transition in terms of the parameters of the solution}

The results of the previous sections show that the thermodynamic geometry of the KBR black hole is formally the same as that of the Kerr--Newman black hole. Let us now discuss the differences, which originate from the fact that the variables $x$ and $y$ of Eq.~(\ref{xy}) do not range freely over the disk $x^2+y^2<1$, as they do for Kerr--Newman black holes, but are restricted to the region (\ref{region}).

The first consequence is that only part of the Davies curve is realized. In the equilibrium space of Fig.~\ref{fig:domain}(b), the Davies curve goes from the Kerr point $(x,y)\simeq(0.393,0)$ to the Reissner--Nordstr\"om point $(0,1/3)$. The KBR black holes cover only the short segment that goes from the Kerr point to the point where the Davies curve meets the ellipse (\ref{ellipse}). Inserting Eq.~(\ref{ellipse}) into Eq.~(\ref{davies}) we find that this point is determined by the root of
\begin{equation}
3y^4-20y^3+22y^2+12y-1=0
\end{equation}
in the interval $0<y<1$, which gives $(x_*,y_*)\simeq(0.370,0.074)$. It corresponds to
\begin{equation}
\frac{Q^2}{J}\simeq0.400\,,\qquad \frac{J}{M^2}\simeq0.574\,,\qquad\frac{|Q|}{M}\simeq0.479\,.
\label{cstar}
\end{equation}
The rest of the curve, which describes the transition of more strongly charged black holes, lies outside the KBR family.

\begin{figure*}[t]
\centering
\includegraphics[width=1\textwidth]{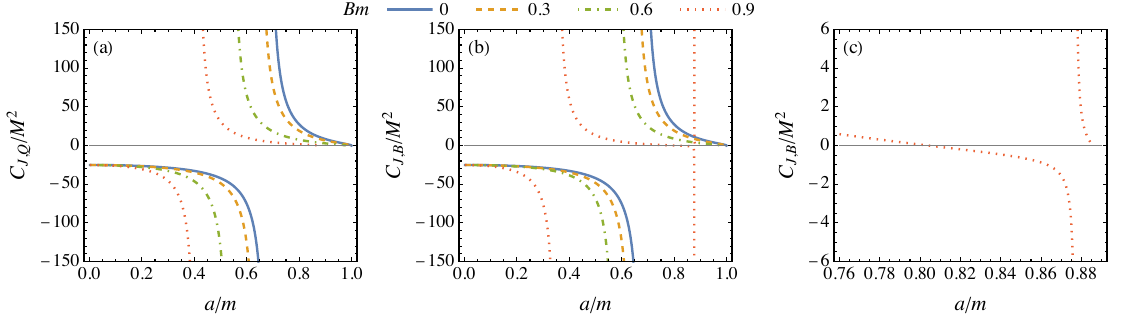}
\caption{Heat capacities of the KBR black hole in units of $M^2$ as functions of $a/m$ for $Bm=0$, $0.3$, $0.6$ and $0.9$. (a) Heat capacity at constant angular momentum and charge. (b) Heat capacity at constant angular momentum and external field. (c) Enlargement of panel (b) for $Bm=0.9$ in the interval $0.76\leq a/m\leq0.89$: $C_{J,B}$ vanishes at $a/m\simeq0.804$ and has a second, very narrow divergence at $a/m\simeq0.877$, close to the extremal limit $a/m\simeq0.885$.}
\label{fig:heat}
\end{figure*}

The second consequence is that the external field determines the position of the phase transition. This is shown in Fig.~\ref{fig:domain}(a), where the Davies curve is represented in the plane of the parameters of the metric, and in Fig.~\ref{fig:heat}(a), where we plot the heat capacity for several values of $Bm$. As the field increases, the transition takes place for smaller values of the rotation parameter. For weak fields we find
\begin{equation}
\frac{a_c}{m}\simeq0.6813-0.404\,B^2m^2\,,
\end{equation}
and the critical value decreases monotonically until the curve reaches the boundary of the domain at $a_c/m\simeq0.37$, $Bm\simeq1.00$. Some values are given in Table~\ref{tab:davies}. In other words, the external field enlarges the range of rotation parameters for which the black hole has a positive heat capacity at constant angular momentum and charge, so that a black hole that is locally unstable in the canonical ensemble in vacuum may become locally stable in a sufficiently strong field. It should be kept in mind that $m$ is not the mass, so that this comparison is made at fixed values of the parameters of the solution. In terms of the physical variables $J/M^2$ and $Q/M$, the shift corresponds to the Kerr--Newman Davies curve evaluated at the induced charge $Q=Q(J,B)$. It is worth noticing that the product $T_cM$ varies only slightly with the field, as shown in the last column of Table~\ref{tab:davies}. This follows from the relation $TM=(1-x^2-y^2)/(8\pi)$, which varies only between $0.0336$ and $0.0341$ along the accessible segment of the Davies curve.

\begin{table}[b]
\caption{Parameters of the KBR black hole at the Davies phase transition for different values of the external field. The first row corresponds to the Kerr black hole.}
\label{tab:davies}
\begin{ruledtabular}
\begin{tabular}{cccccc}
$Bm$ & $a_c/m$ & $M/m$ & $J_c/M^2$ & $|Q_c|/M$ & $T_cM$ \\
\hline
0   & 0.6813 & 1.0000 & 0.6813 & 0      & 0.0336 \\
0.2 & 0.6650 & 0.9676 & 0.6735 & 0.1344 & 0.0337 \\
0.4 & 0.6158 & 0.8699 & 0.6524 & 0.2575 & 0.0338 \\
0.6 & 0.5390 & 0.7202 & 0.6241 & 0.3575 & 0.0339 \\
0.8 & 0.4517 & 0.5572 & 0.5966 & 0.4296 & 0.0340 \\
1.0 & 0.3711 & 0.4168 & 0.5739 & 0.4783 & 0.0341 \\
\end{tabular}
\end{ruledtabular}
\end{table}

\subsection{Black holes in a fixed external field}

The heat capacity $C_{J,Q}$ describes the response of a black hole whose charge is kept fixed. In the KBR spacetime, however, the charge is induced by the external field, see Eq.~(\ref{QJ}). Then it is natural to ask how the black hole responds when the field is fixed by the environment, so that it is $B$, and not $Q$, that remains constant when the black hole exchanges energy. If the entropy changes at fixed $J$ and $B$, the charge adjusts itself according to Eqs.~(\ref{S})--(\ref{Q}). The corresponding heat capacity is
\begin{equation}
C_{J,B}=T\left(\frac{\partial S}{\partial T}\right)_{J,B}=\frac{T}{M_{,SS}+M_{,SQ}\left(\dfrac{\partial Q}{\partial S}\right)_{J,B}}\,,
\label{CJB}
\end{equation}
where $T$ is the temperature (\ref{T}). The first term in the denominator appears in $C_{J,Q}$. The second term is due to the variation of the induced charge and  involves the mixed derivative $M_{,SQ}$. Thus, $C_{J,B}$ is not determined only by the fundamental equation (\ref{fund}); it also contains information about the solution through the function $Q(S,J,B)$, defined locally on regular branches. We have evaluated Eq.~(\ref{CJB}) by computing the derivatives with respect to $m$ and $a$ at fixed $B$,
\begin{equation}
\left(\frac{\partial T}{\partial S}\right)_{J,B}=\frac{\partial(T,J)/\partial(m,a)}{\partial(S,J)/\partial(m,a)}\,.
\label{jac}
\end{equation}

The result is shown in Figs.~\ref{fig:domain}(a) and \ref{fig:heat}(b). For weak fields, the difference between $C_{J,B}$ and $C_{J,Q}$ is small. The two divergence curves agree up to and including terms of order $B^2m^2$; the difference between the corresponding values of $a/m$ is approximately $0.1\,B^4m^4$. They are practically indistinguishable for $Bm\lesssim0.3$. For stronger fields, the two curves separate and the behavior of $C_{J,B}$ becomes richer. The change occurs at
\begin{equation}
Bm=\frac{1}{\sqrt2}\,,
\end{equation}
which is the value at which the mass of the static black hole, Eq.~(\ref{static}), is maximal for a given field. For $Bm>1/\sqrt2$ the denominator of Eq.~(\ref{jac}) vanishes on a curve that starts at $a=0$, $Bm=1/\sqrt2$ and extends up to the boundary $A_2=0$, which it reaches at $Bm\simeq1.12$, $a/m\simeq0.70$. On this curve, the map $(m,a)\to(S,J)$ at fixed $B$ loses local invertibility. On the same curve $C_{J,B}$ vanishes. In addition, for  $1/\sqrt2<Bm\lesssim0.943$ the heat capacity $C_{J,B}$ diverges on two curves instead of one. The new divergence curve also starts at $a=0$, $Bm=1/\sqrt2$ and leaves the domain through the boundary $A_2=0$ at $Bm\simeq1.002$, $a/m\simeq0.32$. The other divergence curve is the continuation of the weak-field curve. For $Bm>1/\sqrt2$, it moves towards the extremal limit, which it reaches at $Bm\simeq0.943$, $a/m\simeq0.866$. For stronger fields, the denominator of Eq.~(\ref{jac}) vanishes on a second curve, located close to the extremal limit, on which $C_{J,B}$ vanishes again. Consequently, for $Bm\gtrsim1.002$ the heat capacity $C_{J,B}$ has no divergences in the physical domain. These curves are shown in Fig.~\ref{fig:domain}(a).

As an example, consider the case $Bm=0.9$ shown in Figs.~\ref{fig:heat}(b) and \ref{fig:heat}(c), for which black holes exist for $a/m<0.885$. The heat capacity $C_{J,B}$ is negative for slowly rotating black holes and diverges at $a/m\simeq0.352$, which is smaller than the value $a/m\simeq0.410$ at which $C_{J,Q}$ diverges. This divergence belongs to the new curve that appears for $Bm>1/\sqrt2$. It is then positive up to $a/m\simeq0.804$, where it vanishes. In the interval $0.804\lesssim a/m\lesssim0.877$ it is negative again, and after a second divergence at $a/m\simeq0.877$, which belongs to the continuation of the weak-field divergence curve, it is positive up to the extremal limit. The second divergence occurs close to the extremal limit and is clearly visible in the enlargement shown in Fig.~\ref{fig:heat}(c). Therefore, in a fixed and sufficiently strong external field, there exists a band of rapidly rotating black holes with negative heat capacity which lies inside the region where $C_{J,Q}$ is positive. This band is not present for the Kerr--Newman black hole and is a genuine effect of the external field within the present formulation.

Some remarks on these results are in order. First, $C_{J,B}$ depends on the normalization of the time generator, $\alpha$ in Eq.~(\ref{TH}), which is fixed by the choice of the mass (\ref{CR}); a different choice would rescale $T$ by a function of $(m,a,B)$ and could shift the zeros and divergences of $C_{J,B}$. Second, the zeros of $C_{J,B}$ do not correspond to phase transitions: they are the points at which the entropy is extremal along the family of black holes with fixed $J$ and $B$, in analogy with the maximum of the static mass at $Bm=1/\sqrt2$. Third, in the static limit $a\to0$ we have $C_{J,B}\to-8\pi M^2$ for any $Bm$, and the point $a=0$, $Bm=1/\sqrt2$, at which both Jacobians in Eq.~(\ref{jac}) vanish, is a degenerate point from which the new curves emanate. Finally, a comparison with the heat capacity at fixed $a$ and $B$ studied in~\cite{Hassanabadi:2026fzz} would be of interest.

It must be noted that the GTD analysis of Sec.~\ref{sec:gtd} is based on the fundamental equation $M(S,J,Q)$, and its geometric results are consistent with the thermodynamic response at constant angular momentum and charge. The response at constant external field, on the other hand, involves additional information about the relation between the induced charge and the parameters of the KBR solution. This suggests extending the GTD analysis to a thermodynamic representation adapted to the external field, for example by considering a different definition of the mass, as discussed in~\cite{Zhang:2026knbr}. We leave this problem for future work.

\section{Thermodynamic topology}
\label{sec:topo}

\subsection{Black holes as topological defects}

We now turn to the topological approach proposed by Wei, Liu and Mann~\cite{Wei:2022dzw}. The starting point is the generalized free energy
\begin{equation}
\mathcal{F}=M-\frac{S}{\tau}\,,
\label{F}
\end{equation}
where $\tau$ is a parameter with dimension of time that can be thought of as the inverse temperature of a cavity surrounding the black hole. The free energy (\ref{F}) is off-shell: it describes a black hole in equilibrium only when $\tau=1/T$. Then, we introduce the vector field
\begin{equation}
\phi=\left(\phi^{r_h},\phi^{\Theta}\right)=\left(\frac{\partial\mathcal{F}}{\partial r_h}\,,\ -\cot\Theta\,\csc\Theta\right)\,,
\label{phi}
\end{equation}
where $r_h=\sqrt{S/\pi}$ is the effective areal radius of the horizon, not the radial coordinate of the KBR metric and $0\leq\Theta\leq\pi$ is an auxiliary angle. The component $\phi^\Theta$ vanishes only at $\Theta=\pi/2$ and diverges at $\Theta=0,\pi$, so that the angular component points outwards at the angular boundaries. The zero points of $\phi$ are located at $\Theta=\pi/2$ and $\partial\mathcal{F}/\partial r_h=0$, i.e., they are the on-shell black holes with temperature $T=1/\tau$. Using Duan's $\phi$-mapping topological current, each zero point is assigned a winding number $w_i$, and the sum
\begin{equation}
W=\sum_iw_i
\end{equation}
is a topological number that characterizes the system~\cite{Wei:2022dzw}. Since $\partial\phi^\Theta/\partial\Theta=1$ at $\Theta=\pi/2$ and $\partial\mathcal{F}/\partial r_h=2\pi r_h\left(T-1/\tau\right)$, the winding number of a zero point is simply
\begin{equation}
w_i={\rm sgn}\left(\frac{\partial\phi^{r_h}}{\partial r_h}\right)_{\rm zp}={\rm sgn}\left(\frac{\partial T}{\partial S}\right)\,,
\label{w}
\end{equation}
where the derivative is taken at constant values of the quantities that define the ensemble. Thus $w=+1$ for locally thermally stable and $w=-1$ for locally thermally unstable black holes in the specified ensemble, away from degenerate zeros. The nondegenerate extrema at which $\partial\tau/\partial r_h=0$ are called generation or annihilation points, because there a pair of zero points with opposite winding numbers appears or disappears when $\tau$ is varied.

\subsection{Canonical ensemble}

Let us first consider the ensemble in which $J$ and $Q$ are fixed. The mass is given by the fundamental equation (\ref{fund}) and, according to Eq.~(\ref{w}),
\begin{equation}
w_i={\rm sgn}\left(M_{,SS}\right)={\rm sgn}\left(\cN\right)={\rm sgn}\left(C_{J,Q}\right)\,.
\label{wcan}
\end{equation}
In the $(x,y)$ plane of Fig.~\ref{fig:domain}(b), a curve of states at constant $J>0$ and $Q$ is a straight line through the origin,
\begin{equation}
y=k\,x\,,\qquad k=\frac{Q^2}{2J}\,,
\end{equation}
along which $x=2\pi J/S$ decreases when the entropy increases. The zero points of $\phi$ lie on the curve $\tau=1/T(S,J,Q)$.

For the Kerr--Newman black hole the straight line runs from the extremal circle, where $\tau\to\infty$, to the origin, where $S\to\infty$ and again $\tau\to\infty$. In between it crosses the Davies curve, where $\tau$ takes its minimum value $\tau_D$. Therefore, for $\tau>\tau_D$ there are two zero points, a small stable black hole with $w=+1$ and a large unstable black hole with $w=-1$, and for $\tau<\tau_D$ there are none. The Davies point is a generation point and the topological number is $W=0$ for any $\tau$, in agreement with~\cite{Wu:2022whe}.

For the charged rotating KBR black hole the situation is different because the straight line leaves the domain (\ref{region}) when it crosses the ellipse (\ref{ellipse}), i.e., at
\begin{equation}
x_{\rm e}=\frac{2k}{1+2k^2}\,,
\end{equation}
which is the limiting state with the maximum entropy (\ref{Smax}). The curve of zero points therefore ends at a finite value of $r_h$, where $\tau$ takes the finite value $\tau_{\rm e}=1/T(S_{\rm max},J,Q)$. Two cases must be distinguished, depending on whether the end point is reached after or before the Davies point. The two cases are separated by the critical ratio $Q^2/J\simeq0.400$ given in Eq.~(\ref{cstar}). In the following, inequalities involving this numerical value refer to the exact critical ratio.

\begin{figure*}[t]
\centering
\includegraphics[width=1\textwidth]{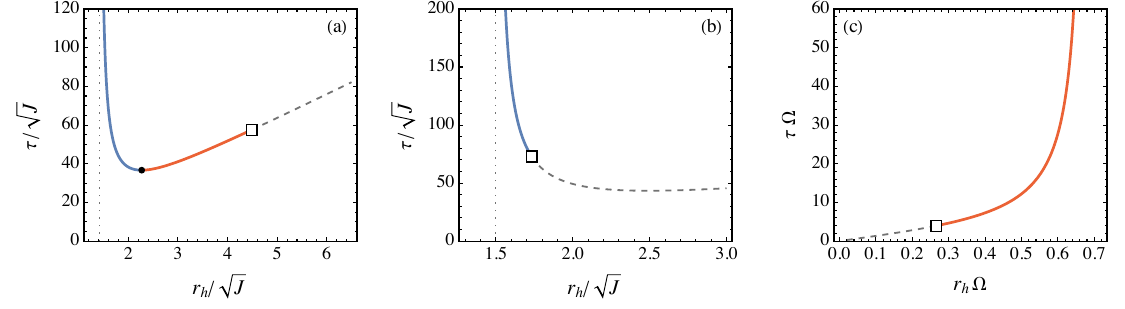}
\caption{Curves of zero points of the vector field $\phi$ in the $(r_h,\tau)$ plane. Solid lines correspond to KBR black holes, blue for stable ($w=+1$) and red for unstable ($w=-1$) configurations. Dashed gray lines are the continuation of the curves for the Kerr--Newman black hole, which is not realized in the KBR family. The white squares mark the excluded boundary states, corresponding to the maximum entropy (\ref{Smax}) in (a) and (b), and the minimum entropy in (c). (a) Canonical ensemble with $Q^2/J=0.1$; the black dot is the generation point, which coincides with the Davies point. (b) Canonical ensemble with $Q^2/J=1$; the vertical dotted lines in (a) and (b) indicate the extremal black hole. (c) Grand canonical ensemble with $\Psi=0.2$. In (a) and (b) the quantities are measured in units of $\sqrt J$, and in (c) in units of $1/\Omega$.}
\label{fig:tau}
\end{figure*}

(i) For $Q^2/J<0.400$ the Davies point belongs to the KBR family and both branches exist, but the unstable branch is cut off at $\tau=\tau_{\rm e}$. This case is shown in Fig.~\ref{fig:tau}(a). For $\tau<\tau_D$ there are no black holes and $W=0$. For $\tau_D<\tau<\tau_{\rm e}$ there are one stable and one unstable black hole and $W=1-1=0$, as in the Kerr--Newman case. For $\tau>\tau_{\rm e}$, however, only the stable black hole remains and
\begin{equation}
W=+1\,.
\end{equation}

(ii) For $Q^2/J>0.400$ the straight line leaves the domain before reaching the Davies curve. Only the stable branch exists and there is no interior generation point. Thus $W=0$ for $\tau<\tau_{\rm e}$ and $W=+1$ for $\tau>\tau_{\rm e}$, see Fig.~\ref{fig:tau}(b). At the critical ratio the Davies point coincides with the excluded boundary, and the same classification applies away from the threshold. For $Q=0$ and $J>0$, the Kerr result is recovered. The winding-number classification here refers to regular zeros away from the generation and boundary thresholds.

\begin{figure*}[t]
\centering
\includegraphics[width=1\textwidth]{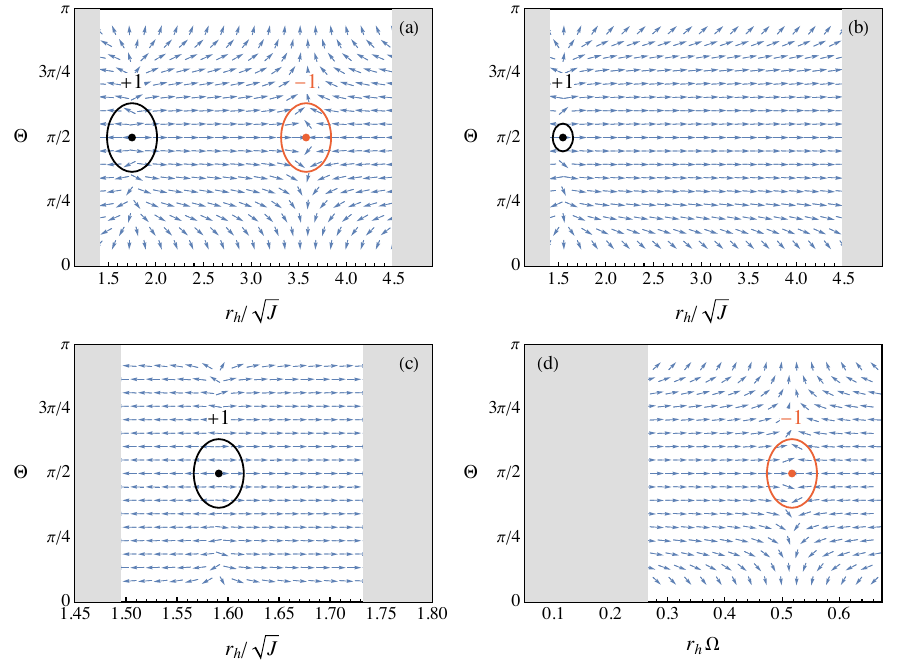}
\caption{Unit vector field $n=\phi/|\phi|$ in the $(r_h,\Theta)$ plane. The dots are the zero points, the closed curves are the contours used to compute the winding numbers, and the number next to each zero point is its winding number. No KBR black holes exist in the gray regions. (a) Canonical ensemble, $Q^2/J=0.1$ and $\tau/\sqrt J=47$: one stable and one unstable black hole, $W=0$. (b) The same for $\tau/\sqrt J=86$: only the stable black hole is left, $W=+1$. (c) Canonical ensemble, $Q^2/J=1$ and $\tau/\sqrt J=146$: $W=+1$. (d) Grand canonical ensemble, $\Psi=0.2$ and $\tau\,\Omega=13.57$: $W=-1$. In order to make the direction of the arrows visible, the horizontal component of $\phi$ has been multiplied by a constant factor in each panel (60, 60, 300 and 8, respectively); this does not change the zero points or the winding numbers. In (d), the extremal limit lies at $r_h\Omega\simeq0.680$, outside the plotted range.}
\label{fig:vector}
\end{figure*}

We have confirmed these results by computing the winding numbers numerically as contour integrals of the direction of the unit vector $n=\phi/|\phi|$ around each zero point. The corresponding vector fields are shown in Fig.~\ref{fig:vector}(a)--(c). For example, for $Q^2/J=0.1$ the black holes exist for $1.415<r_h/\sqrt J<4.483$, the generation point is at $r_h/\sqrt J\simeq2.269$ with $\tau_D/\sqrt J\simeq36.65$, and the end point has $\tau_{\rm e}/\sqrt J\simeq57.47$. For $\tau/\sqrt J=47$ we find two zero points, at $r_h/\sqrt J\simeq1.749$ and $3.578$, with winding numbers $+1$ and $-1$. For $\tau/\sqrt J=86$ we find only one zero point, at $r_h/\sqrt J\simeq1.548$, with winding number $+1$.

In the language of the universal classification of~\cite{Wei:2024gfz}, the Kerr--Newman black hole belongs to the class $W^{0+}$~\cite{Zhu:2024rot}, in which the innermost black hole is stable and the outermost one is unstable. The KBR black hole behaves in the same way only in a window of temperatures. At low temperatures, $T<1/\tau_{\rm e}$, only the stable branch remains, so that the innermost and the outermost black holes are both stable, as in the class $W^{1+}$. However, the KBR black hole does not fit into this classification, which assumes that the topological number is independent of $\tau$ and is fixed by the asymptotic behavior of $\tau$ at the ends of the range of $r_h$. In the KBR case, $W$ depends on $\tau$ because the equilibrium space has a boundary, the state of maximum entropy, at which $\tau$ is finite and through which the unstable defect leaves the system. Topological numbers that depend on $\tau$ have also been found in other systems~\cite{Wu:2024tdep}; in the KBR case the dependence has a simple origin in the boundary of the physical domain. We conclude that the topological number is not determined by the fundamental equation alone. It also depends on the domain in which the fundamental equation is valid, here the restriction $A_2>0$ discussed in Sec.~\ref{sec:kbr}, and it is precisely in this respect that the KBR black hole differs from the Kerr--Newman black hole.

\subsection{Grand canonical ensemble}

If the angular velocity and the electric potential are fixed instead of $J$ and $Q$, the generalized free energy is
\begin{equation}
\mathcal{F}=M-\Omega J-\Psi Q-\frac{S}{\tau}=H(S,\Omega,\Psi)-\frac{S}{\tau}\,,
\end{equation}
where $H$ is the potential introduced in Sec.~\ref{sec:gtd}. In this case Eq.~(\ref{w}) gives
\begin{equation}
w_i={\rm sgn}(H_{,SS})={\rm sgn}(C_{\Omega,\Psi})=-1\,.
\label{wgc}
\end{equation}
Since $H_{,SS}<0$, the temperature decreases monotonically along each regular branch at fixed $\Omega$ and $\Psi$. For the charged rotating family considered here ($\Omega\ne0$, $0<|\Psi|<1$), the small-entropy states, for which $x\to0$ and $y\to\Psi^2$, are excluded by Eq.~(\ref{region}). The allowed branch starts at a finite limiting entropy. There are no interior generation or annihilation points, and the topological number is
\begin{equation}
W=\begin{cases}
0,&\tau<\tau_{\rm min},\\
-1,&\tau>\tau_{\rm min},
\end{cases}
\end{equation}
where $\tau_{\rm min}$ is the limiting inverse temperature at the boundary. This is illustrated in Figs.~\ref{fig:tau}(c) and \ref{fig:vector}(d) for $\Psi=0.2$, where the KBR black holes exist for $r_h\Omega>0.265$, i.e., for $\tau\,\Omega>3.94$.

\subsection{Correspondence between GTD and thermodynamic topology}
\label{sec:corr}

The results of this section and of Sec.~\ref{sec:gtd} were obtained with two different methods, but they are clearly related. We now make the relation explicit; for related discussions see~\cite{Hazarika:2025euler,Sekhmani:2025rmbh,Zhang:2026unify}.

Consider first the canonical ensemble. The metric $g^{II}$ of Eq.~(\ref{gIIkbr}) is the sum of the term $-MM_{,SS}\,dS^2$ and of a two-dimensional block in the variables $(J,Q)$ which, according to Eq.~(\ref{minor}) and to $M_{,JJ}>0$, is positive definite. The signature of $g^{II}$ is therefore determined by the sign of $M_{,SS}$ alone, and comparing with Eq.~(\ref{wcan}) we obtain
\begin{equation}
w_i={\rm sgn}(M_{,SS})\,.
\label{corr1}
\end{equation}
Thus, $g^{II}$ is Lorentzian, with signature $(-,+,+)$, at states with $w=+1$, and Riemannian, with signature $(+,+,+)$, at states with $w=-1$. At an interior Davies point, singularity condition II reduces to $M_{,SS}=0$. Along a canonical curve crossing this point, the metric changes signature and its curvature diverges. For the simple extrema considered here, we obtain
\begin{equation}
\text{generation/annihilation point}
\ \Longleftrightarrow\ D^{II}=0\,.
\label{corr2}
\end{equation}
The disappearance of a defect through the boundary of the physical domain is a distinct phenomenon and does not require a curvature singularity.

In the grand canonical ensemble, the relevant response is $C_{\Omega,\Psi}$. Its negative sign yields
\begin{equation}
w_i={\rm sgn}(C_{\Omega,\Psi})=-1
\label{corr3}
\end{equation}
for every regular zero. The absence of solutions of singularity condition I in the physical domain agrees with the absence of interior generation and annihilation points. Here $w={\rm sgn}(H_{,SS})$, and $H_{,SS}=\det(M_{,ab})/(M_{,JJ}M_{,QQ}-M_{,JQ}^2)$ is the Schur complement of the $(J,Q)$ block of the Hessian of $M$. Since this block is positive definite, the signature of $g^I$ is determined by the sign of $H_{,SS}$. With
\begin{equation}
\det(M_{,ab})=-\frac{\pi^{3/2}\,\cP_I}{4\,S^{7/2}\,\Xi^{3/2}}<0\,,
\end{equation}
the metric $g^I$ has Lorentzian signature $(-,+,+)$ throughout the physical domain, where $w=-1$. Hence the relation between signature and stability depends on the metric: a Lorentzian signature corresponds to $w=+1$ for $g^{II}$ and to $w=-1$ for $g^I$.

Finally, the topological number itself can be expressed in terms of the behavior of the system at the two ends of the curve of zero points. For a continuous temperature along a connected branch, with simple zeros and nonzero limiting values of $T-1/\tau$ at the two ends, consecutive zero points have opposite winding numbers. Consequently,
\begin{equation}
W=\frac{1}{2}\left[{\rm sgn}\left(T-\frac1\tau\right)_{\rm out}-{\rm sgn}\left(T-\frac1\tau\right)_{\rm in}\right]\,,
\label{corr4}
\end{equation}
where ``in'' and ``out'' denote the states with the minimum and the maximum entropy that are available in the ensemble; this is the one-dimensional degree formula for the function $T-1/\tau$ along the branch. In the canonical ensemble the inner end is the extremal black hole, where $T=0$. For the Kerr--Newman black hole the outer end is $S\to\infty$, where again $T\to0$, and Eq.~(\ref{corr4}) gives $W=0$. For the KBR black hole the outer end is the state with $S=S_{\rm max}$, where $T=1/\tau_{\rm e}>0$, and Eq.~(\ref{corr4}) gives $W=+1$ for $\tau>\tau_{\rm e}$.

Equation (\ref{corr4}) also shows how much of the GTD information is contained in the topological number. If the temperature tends either to zero or to infinity at both ends, the right-hand side does not depend on $\tau$, and it can be written as
\begin{equation}
W=\frac{s_{\rm out}}{2}\left[1+(-1)^{N_D}\right]\,,
\label{bridge}
\end{equation}
where $N_D$ is the number of simple zeros of $M_{,SS}$ along the curve (with no other sign changes of this derivative), i.e., the number of curvature singularities of $g^{II}$, and $s_{\rm out}$ is the sign of $M_{,SS}$ at the outer end. For instance, $N_D=1$ and $s_{\rm out}=-1$ give $W=0$ for the Kerr--Newman black hole, and $N_D=0$ and $s_{\rm out}=-1$ give $W=-1$ for the Schwarzschild black hole. Thus, in this case the topological number retains only the parity of the number of GTD singularities, together with the sign of the response at the outer end. This is closely related to the classification by the number of extrema of the temperature curve discussed in~\cite{Zhang:2026unify}. Notice also that the singularity condition of $g^{II}$ is the product $M_{,SS}\left(M_{,JJ}M_{,QQ}-M_{,JQ}^2\right)=0$, while the winding number is sensitive to the first factor only; for the fundamental equation (\ref{fund}) this makes no difference because the second factor never vanishes. The KBR black hole does not satisfy the assumption that leads to Eq.~(\ref{bridge}): at the outer end the temperature is finite and different from zero, the topological number depends on $\tau$, and it is necessary to use the more general relation (\ref{corr4}), which contains information about the boundary of the equilibrium space.

The relations (\ref{corr1})--(\ref{corr3}) were derived here for the fundamental equation (\ref{fund}), but the argument extends to systems with a positive definite Hessian block in the variables other than entropy, provided the relevant singularity conditions yield actual curvature singularities and the extrema are simple. The correspondence is summarized in Table~\ref{tab:corr}.

\begin{table*}[t]
\caption{Correspondence between the GTD and the topological descriptions of the KBR black hole.}
\label{tab:corr}
\begin{ruledtabular}
\begin{tabular}{lll}
 & Geometrothermodynamics & Thermodynamic topology \\
\hline
Basic object & Metrics $g^{I}$, $g^{II}$, $g^{III}$ on the equilibrium space & Vector field $\phi$ from $\mathcal{F}=M-S/\tau$ \\
Black hole state & Point of the equilibrium space & Zero point (defect) of $\phi$ \\
Stability at fixed $J,Q$ & Signature of $g^{II}$: $(-,+,+)$ stable, $(+,+,+)$ unstable & $w=+1$ stable, $w=-1$ unstable \\
Stability at fixed $\Omega,\Psi$ & Regular $R^I$; negative $C_{\Omega,\Psi}$; Lorentzian $g^I$ & $w=-1$ for all states \\
Davies transition & Curvature singularity, $R^{II}\to\infty$ & Generation point of a pair of defects \\
No transition at fixed $\Omega,\Psi$ & $R^I$ regular & No generation or annihilation points \\
Effective interaction & Sign and magnitude of $R^{II}$ & -- \\
Global characterization & Boundary of the equilibrium space & Topological number $W$ \\
Bound $S<S_{\rm max}$ & Part of the Davies curve is removed & $W=+1$ instead of $0$ at low temperature \\
\end{tabular}
\end{ruledtabular}
\end{table*}

\subsection{Comparison of the two methods}

Having applied both methods to the same system, we can comment on their advantages and limitations.

The topological method is simple. It requires only the temperature as a function of the entropy, i.e., the first derivatives of the fundamental equation, and the result is an integer that is invariant under continuous deformations that preserve the boundary conditions and regularity of the zeros. It is therefore the natural tool to classify black holes and to compare different families of solutions. It is also sensitive to global properties: in our case, it is the topological number that shows most directly that the KBR black hole is not equivalent to the Kerr--Newman black hole, because it detects that the equilibrium space has a boundary. On the other hand, an integer contains little information. The winding numbers characterize local thermal stability, but not how strong the response of the system is, and they must be computed separately for each ensemble, starting from a different free energy.

GTD is more demanding, since the metrics contain the second derivatives of the fundamental equation and the curvature contains derivatives up to the fourth order. In return, it provides local and quantitative information. The curvature scalars are functions on the equilibrium space, are derived from metrics induced by Legendre-invariant metrics on the phase space, and  not only locate the phase transitions, but also describe how the system approaches them. Moreover, the sign and the zeros of the curvature give information about the effective interaction, such as the change from repulsive to attractive behavior found in Sec.~\ref{sec:gtd} inside the stable phase. This structure is invisible to the topological method, for which all the stable states are equivalent. The curvature analysis gives local information, while the boundary of the equilibrium space provides additional global information through the restriction (\ref{Smax}).

In summary, the two methods are complementary. Thermodynamic topology is better suited to answer the questions of how many black hole states exist at a given temperature, whether they are stable, and to which topological class the system belongs. GTD is better suited to answer the questions of where exactly the phase transitions are, how the response functions behave, and what the character of the effective interaction is. The correspondence (\ref{corr1})--(\ref{corr4}) shows that the first set of answers can be read off from the signature of the GTD metrics and from the boundary of the equilibrium space, whereas the curvature scalars provide complementary information about the thermodynamic response and effective interaction.

\section{Conclusions}
\label{sec:con}

We have studied the thermodynamic properties of the Kerr--Bertotti--Robinson black hole by means of geometrothermodynamics and thermodynamic topology. Our starting point was the quasi-homogeneous fundamental equation given by the Christodoulou--Ruffini mass formula, which has the same form as for the Kerr--Newman black hole. The main question was then whether the restrictions that the induced charge imposes on the physical equilibrium space modify the thermodynamic properties of the black hole.

We obtained the three GTD metrics in the mass representation and analyzed their curvature scalars by using singularity conditions I, II and III. The regular behavior of $R^I$ is consistent with the absence of divergences of the heat capacity $C_{\Omega,\Psi}$, which is negative throughout the non-extremal physical domain. The singularities of $R^{II}$ reproduce the Davies curve, where the heat capacity $C_{J,Q}$ diverges and changes sign. The regular behavior of $R^{III}$ in the charged rotating physical domain confirms the absence of additional curvature singularities. Thus, the three GTD metrics provide a consistent description of the thermodynamic properties of the KBR black hole. In the enthalpy representation, singularity condition I also leads to the Davies curve. The sign of $R^{II}$ suggests that the effective microscopic interaction is repulsive in the region of negative $C_{J,Q}$ and in part of the region of positive $C_{J,Q}$, and becomes attractive close to extremality.
This interpretation is only effective, since the microscopic degrees of freedom of black holes are not known, and it depends on the representation: the curvature of $g^I$ in the enthalpy representation is negative on both sides of the Davies transition.

The answer to the question posed above is that the two black holes, although described by the same fundamental equation, have different physical equilibrium spaces, and this has clear thermodynamic consequences. The charge of the KBR black hole is induced by its rotation in the external field. For given nonzero $J$ and $Q$, the entropy of the configurations with $A_2>0$ is bounded from above by $S_{\rm max}=\pi(Q^4+2J^2)/Q^2$. In the plane of dimensionless variables, this restriction corresponds to the exterior of an ellipse. As a consequence, only the part of the Davies curve with $Q^2/J\lesssim0.40$, i.e., $|Q|/M\lesssim0.48$, is physically accessible for positive $J$. The external field shifts the phase transition towards smaller values of the rotation parameter, from $a/m\simeq0.681$ for the Kerr black hole to $a/m\simeq0.37$ for $Bm\simeq1$.

The upper bound on the entropy also restricts the thermodynamic branches in the canonical ensemble. Below the critical ratio $Q^2/J\simeq0.40$, the topological number is $W=0$ in a range of temperatures and $W=+1$ at low temperatures. Above this critical ratio, $W=+1$ whenever equilibrium configurations exist and $W=0$ otherwise. In the grand canonical ensemble, $W=-1$ when an equilibrium configuration exists and $W=0$ otherwise.

On the methodological side, we made explicit the relation between the signature of $g^{II}$ and the winding numbers in the canonical ensemble; for $g^I$ in the grand canonical ensemble the relation between signature and stability is reversed. Singularity condition II and the corresponding curvature singularities identify the generation or annihilation points of pairs of defects in the interior of the physical domain. In contrast, the passage of a defect through the boundary can change the total topological number without a curvature singularity. The topological number is determined by the behavior of the temperature at the boundary of the equilibrium space. The two methods provide complementary information: thermodynamic topology classifies the thermodynamic branches, whereas the GTD curvature analysis provides quantitative information about the phase transitions and the effective interaction.

We also considered the response of the black hole at constant angular momentum and external field. For weak fields, the heat capacity $C_{J,B}$ behaves as $C_{J,Q}$. For $1/\sqrt{2}<Bm\lesssim0.94$, an additional divergence appears, whereas for $Bm\gtrsim1.00$ the heat capacity has no divergences in the physical domain. The heat capacity vanishes on curves where the transformation from the parameters of the solution to $(S,J)$ at fixed $B$ has a singular differential. Moreover, there is a region of rapidly rotating configurations in which $C_{J,B}$ is negative while $C_{J,Q}$ is positive. These results show that the thermodynamic response depends on the physical constraints imposed on the system as well as on its fundamental equation; they also depend on the normalization of the temperature, i.e., on the choice of the mass.

It must be noted that our analysis relies on the thermodynamic formulation of HCW, in which the external field does not appear as an independent thermodynamic variable. A key question is then whether a GTD description adapted to the response in a constant external field can be obtained from the alternative formulation in which $B$ is an independent variable with its own conjugate quantity~\cite{Zhang:2026knbr}. Another open question is the thermodynamic interpretation of the configurations with $A_2<0$, in view of the global structure of the KBR spacetime~\cite{Zhou:2026kbr,Zhou:2026notes,Zhou:2026knbrext}. It would also be interesting to extend the analysis to the uncharged KBR black hole~\cite{Kubiznak:2026kbr} and to the general Kerr--Newman--Bertotti--Robinson family~\cite{Ovcharenko:2026knbr,Zhang:2026knbr}. Finally, following~\cite{Ladino:2025kads,Ladino:2026sgra,Quevedo:2026review}, one may ask whether the phase transition structure induced by the external field leaves an imprint on the shadow of the black hole, which could relate the thermodynamic properties discussed here to observable quantities.

\begin{acknowledgments}

AI acknowledges financial support from SECIHTI-Mexico through the National Postgraduate
Scholarship Program (CVU 2222058). This work was partially supported by UNAM-DGAPA-PAPIIT, Grant No.~108225, and Conahcyt, Grant No.~CBF-2025-I-243.
\end{acknowledgments}

\appendix

\section{Explicit expressions}
\label{app:der}

In terms of the variables $x$, $y$ and $\Xi$ defined in Sec.~\ref{sec:thermo}, the second derivatives of the fundamental equation (\ref{fund}) are
\begin{eqnarray}
M_{,SS}&=&\frac{\cN}{8\sqrt{\pi}\,S^{3/2}\,\Xi^{3/2}}\,,\\
M_{,JJ}&=&\frac{2\pi^{3/2}(1+y)^2}{S^{3/2}\,\Xi^{3/2}}\,,\\
M_{,QQ}&=&\frac{\sqrt{\pi}\left[x^2(1+3y)+(1+y)^3\right]}{S^{1/2}\,\Xi^{3/2}}\,,\\
M_{,SJ}&=&-\frac{\sqrt{\pi}\,x\left(x^2+y^2+4y+3\right)}{2\,S^{3/2}\,\Xi^{3/2}}\,,\\
M_{,SQ}&=&-\frac{\sqrt{y}\left[x^2(y-1)+(1+y)^3\right]}{2\,S\,\Xi^{3/2}}\,,\\
M_{,JQ}&=&-\frac{2\pi\,x\sqrt{y}\,(1+y)}{S\,\Xi^{3/2}}\,,
\end{eqnarray}
where $\cN$ is given in Eq.~(\ref{N}). The last two expressions are written for $Q>0$; they change sign for $Q<0$, which does not affect any of the results of this work.

The polynomial associated with the possible zeros of $D^{III}$ is
\begin{eqnarray}
\cP_{III}&=&9x^8-36x^6-54x^4+36x^2-19\nonumber\\
&&+\left(11x^8-108x^6-250x^4+172x^2-81\right)y\nonumber\\
&&-\left(96x^6+472x^4-328x^2+96\right)y^2\nonumber\\
&&-\left(24x^6+504x^4-208x^2-32\right)y^3\nonumber\\
&&-\left(322x^4+236x^2-82\right)y^4\nonumber\\
&&-\left(94x^4+500x^2+154\right)y^5\nonumber\\
&&-\left(320x^2+376\right)y^6-\left(72x^2+296\right)y^7\nonumber\\
&&-103y^8-13y^9\,.
\end{eqnarray}

\bibliography{ref}

\end{document}